\documentclass[twocolumn,prl,amsmath,amssymb,superscriptaddress]{revtex4-1}
\usepackage[utf8]{inputenc}
\usepackage{amsfonts,amsmath,amssymb}
\usepackage{graphicx}
\usepackage{bm} 
\usepackage{mathrsfs}
\usepackage{subfigure}
\usepackage{textcomp}
\usepackage{hyperref}
\usepackage[flushleft]{threeparttable}
\usepackage[per-mode=symbol]{siunitx}
\usepackage[version=3]{mhchem}

\DeclareSIUnit\intensity{\watt\per\centi\meter\squared}
\DeclareSIUnit\fieldstrength{\volt\per\centi\meter}
\usepackage{xspace}

\DeclareUnicodeCharacter{2009}{\,}

\newcommand{\degree}{\ensuremath{^\circ}}%

\newlength{\figwidth}
\newlength{\figwidthwide}
\let\orgautoref\autoref
\providecommand{\Autoref}{%
  \def\equationautorefname{Equation}%
  \def\figureautorefname{Figure}%
  \def\subfigureautorefname{Figure}%
  \orgautoref}
\renewcommand{\autoref}{%
  \def\equationautorefname{Eq.}%
  \def\figureautorefname{Fig.}%
  \def\subfigureautorefname{Fig.}%
  \orgautoref}

\usepackage{color}
\usepackage[normalem]{ulem}
\usepackage{cancel}
\definecolor{darkgreen}{rgb}{0.0,0.7,0.0}

\usepackage{xcolor}

\newcommand{\XsSg}{\ensuremath{\text{X}\,^1\Sigma_{\text{g}}^+}}
\newcommand{\atSu}{\ensuremath{\text{a}\,^3\Sigma_{\text{u}}^+}}

\begin{document}

\title{Sensing the size of a nanodroplet by laser-induced Coulomb explosion of a diatomic molecule}

\author{Henrik H. Kristensen}
\thanks{These authors contributed equally to the work.}
\affiliation{Department of Chemistry, Aarhus University, Langelandsgade 140, DK-8000 Aarhus C, Denmark}

\author{Emil Hansen}
\thanks{These authors contributed equally to the work.}
\affiliation{Department of Physics and Astronomy, Aarhus University, Ny Munkegade 120, DK-8000 Aarhus C, Denmark}

\author{Ernesto García-Alfonso}
\affiliation{Laboratoire Collisions, Agrégats, Réactivité (LCAR), Université de Toulouse, CNRS, 31062 Toulouse, France}

\author{Jeppe K. Christensen}
\affiliation{Department of Chemistry, Aarhus University, Langelandsgade 140, DK-8000 Aarhus C, Denmark}

\author{Jai Khatri}
\affiliation{Department of Chemistry, Aarhus University, Langelandsgade 140, DK-8000 Aarhus C, Denmark}

\author{Lorenz Kranabetter}
\affiliation{Department of Chemistry, Aarhus University, Langelandsgade 140, DK-8000 Aarhus C, Denmark}

\author{Nadine Halberstadt}
\affiliation{Laboratoire Collisions, Agrégats, Réactivité (LCAR), Université de Toulouse, CNRS, 31062 Toulouse, France}

\author{Henrik Stapelfeldt}
\email[]{henriks@chem.au.dk}
\affiliation{Department of Chemistry, Aarhus University, Langelandsgade 140, DK-8000 Aarhus C, Denmark}

\date{\today}

\begin{abstract}

An intense 50-fs laser pulse doubly ionizes rubidium dimers, \ce{Rb2}, located on the surface of helium nanodroplets, which leads to Coulomb explosion into a pair of \ce{Rb+} ions. The angle between their final velocity  vectors is less than the \SI{180}{\degree} expected from momentum conservation in an unperturbed two-body breakup.  The angle of deviation from \SI{180}{\degree} follows a log-normal distribution with a peak position that shifts to larger values as the average droplet size increases and is larger for \ce{Rb2} in the lowest-lying triplet state, \atSu{} than for \ce{Rb2} in the \XsSg{} ground state. The experimental findings agree well with the results of helium time-dependent density-functional-theory (TDDFT) simulations, which show that the polarizability interaction between the electric field from the fragment ions and the helium droplet causes a droplet-size and quantum-state-dependent bending of the \ce{Rb+} trajectories.

\end{abstract}

\maketitle 

\section{Introduction}

In the past 30 years, superfluid helium nanodroplets have become important finite-size systems in low-temperature physics and unique quantum solvents in chemical physics~\cite{mauracher_cold_2018,Toennies2022,albertini_chemistry_2022}. Many processes in these nanoscale objects, including collective excitations and dopant-helium energy transfer, depend inherently on droplet size. Moreover, because helium nanodroplets dissipate energy primarily by evaporation of He atoms, changes in size provide a direct observable of dopant-solvent energy transfer. Currently, size distributions are determined using results from the pioneering work of the Toennies group~\cite{lewerenz_new_1993,toennies_superfluid_2004}, which typically only enables statistical information on energy exchange, relaxation, and chemical reactions. Ideally, such processes would be studied in individual droplets of known size while tracking their size in time. Ionized droplets can be size-selected by mass spectrometry~\cite{gonzalez-lezana_solvation_2020}, but the charge may perturb the processes under study, and no equivalent method exists for individual neutral droplets. Here, we introduce an approach based on Coulomb explosion of a diatomic probe molecule that could ultimately determine the size of individual neutral helium droplets at a given time.

Coulomb explosion occurs when rapid removal of two or more electrons causes a molecule to fragment into cations. Introduced in the mid-1980s by stripping electrons from fast molecular ions in thin metal foils, Coulomb explosion imaging enabled bond distances and angles to be inferred from fragment kinetic energies and emission directions~\cite{vager_coulomb_1989}. Its implementation with intense femtosecond laser pulses~\cite{codling_dissociative_1993,posthumus_dynamics_2004} greatly expanded its scope~\cite{yatsuhashi_multiple_2018} enabling studies of neutral molecules and clusters, their instantaneous orientation and alignment~\cite{larsen_aligning_1999,rosca-pruna_experimental_2001,dooley_direct_2003}, and intra-~\cite{ergler_spatiotemporal_2006,hansen_control_2012,burt_coulomb-explosion_2017,endo_capturing_2020,robertson_ultrafast_2025,wang_time-resolved_2026} and intermolecular dynamics~\cite{albrechtsen_observing_2023,lu_intermolecular_2024,ye-Coulomb-pra-2025,christensen_complex_2025} in real time.

Thus, Coulomb explosion has become a powerful tool for characterizing the structure and dynamics of the multiply ionized system, with recent developments extending to intense femtosecond x-ray pulses ~\cite{li_imaging_2025,richard_imaging_2025,green_visualizing_2025,cheng_imaging_2026}. Here, we demonstrate a different application: sensing the size of a nano-object through its perturbation of fragment-ion trajectories from Coulomb explosion of a nearby diatomic molecule. Experiment and theory show that \ce{Rb+} ions from Coulomb explosion of \ce{Rb2} on the surface of He nanodroplets follow trajectories whose bending depends on the droplet radius. This size dependence offers a route toward selecting narrow droplet-size distributions and extends Coulomb explosion imaging to probing the size and shape of helium droplets and other rare-gas clusters.

\section{Principle of the process studied}

\begin{figure}
\includegraphics[width=8.5 cm]{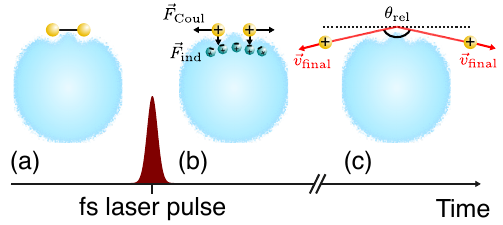}%
\caption{Principle of the experiment. (a) Starting point: A Rb dimer at the He droplet surface. (b) Immediately after laser-induced double ionization of \ce{Rb2}: The \ce{Rb+} ions repel each other, $\vec{F}_\text{Coul}$, but they are also attracted to the droplet, $\vec{F}_\text{ind}$, due to the polarizability interaction. (c) Final situation: The \ce{Rb+} ions have reached their final velocity after the Coulomb explosion and travel at a relative angle $\theta_\text{rel}$. The individual parts shown are not to scale.  }
\label{fig:principle}
\end{figure}

The system and principle of the process studied are illustrated in \autoref{fig:principle}. Initially, \autoref{fig:principle}(a), an alkali dimer, here \ce{Rb2}, is located in a shallow dimple at the surface of a liquid helium nanodroplet~\cite{ancilotto_sodium_1995,guillon_theoretical_2011}. 
At time zero, the droplet is irradiated by a 50 fs laser pulse, sufficiently intense to doubly-ionize \ce{Rb2} yet weak enough to avoid ionization of the \ce{He} atoms. The potential curve for the \ce{Rb2^{2+}} ion formed is purely repulsive and therefore \ce{Rb2^{2+}} dissociates into two \ce{Rb+} ions. Had \ce{Rb2} been isolated, the mutual electrostatic force on the \ce{Rb+} ions, indicated by $\vec{F}_\text{Coul}$ in \autoref{fig:principle}(b), would lead to a relative emission direction of \SI{180}{\degree}. However, the electric field from each of the \ce{Rb+} ions, $\vec{E}_\text{ion}$, polarizes the He atoms in the droplet and thereby creates a force, indicated by $\vec{F}_\text{ind}$ in \autoref{fig:principle}(b), on each ion towards the surface due to the interaction between $\vec{E}_\text{ion}$ and the induced dipole moment of the \ce{He} atoms. As a result, we expect that the ion trajectories will be bent, illustrated in \autoref{fig:principle}(c) to an extent given by the size of the droplet and the speed of the \ce{Rb+} ions.

The purpose of our work is to investigate this unexplored phenomenon. Experimentally, we measure the 3-dimensional velocity vectors of the \ce{Rb+} ions, and thus their relative emission angle, for a number of different average radii of the droplet.  The Rb dimers are initially populated in either the \XsSg{} ground state or in the lowest-lying \atSu{} state. This provides an opportunity for testing the importance of the ion velocity because \ce{Rb+} ions originating from the \XsSg{} state move faster apart than those from the \atSu{} state~\cite{kristensen_quantum-state-sensitive_2022} due to the smaller equilibrium distance (4.2 {\AA} versus 6.1 {\AA})~\cite{ladjimi_diatomic_2024}.

\section{Experimental setup}

Most of the experimental setup was reported before~\cite{kristensen_laser-induced_2023}, so the description here is brief. Helium (\ce{^4He}) gas at a stagnation pressure of \SI{25}{\bar} is expanded through a 5-$\mu$m-diameter nozzle with a temperature, $T_\text{nozzle}$, between 11 and 16 K to produce a beam of liquid helium droplets with an expected average radius, $\langle R \rangle$, between 27 and 54 {\AA}~\cite{toennies_superfluid_2004}. The droplets pass through a doping cell containing a dilute vapor of Rb atoms. The Rb sample temperature was varied between 50 and \SI{80}{\degree C} to optimize the dimer signal for the different nozzle temperatures used. Some of the droplets pick up two Rb atoms, which leads to formation of a Rb dimer on the droplet surface~\cite{stienkemeier_spectroscopy_1995}. The doped droplets enter a 5-plate velocity map imaging (VMI) spectrometer~\cite{eppink_velocity_1997,zhao_coincidence_2017} in the center of which they are irradiated by a focused, linearly polarized laser beam consisting of 50-fs-long pulses (FWHM) with a central wavelength of 800 nm and peak intensity 1.2$\times$10$^{14}$~W/cm$^2$. The laser irradiation creates \ce{Rb+} ions and they are projected onto a microchannel plate detector backed by a phosphor screen. The light from the phosphor screen is collected by a TPX3CAM to measure the arrival time and the position on the detector~\cite{nomerotski_imaging_2019,zhao_coincidence_2017}. From these ion hit data, we determine the three-dimensional (3D) velocity vector ($v_x$, $v_y$, $v_z$) of each \ce{^{85}Rb+} ion recorded. Here $x$ and $y$ refer to the directions in the detector plane and $z$ the direction along the flight axis of the VMI spectrometer, following the method outlined in Ref. \cite{bromberger_shot-by-shot_2022}.

\section{Results and discussion}

\begin{figure}
\includegraphics[width=8.5 cm]{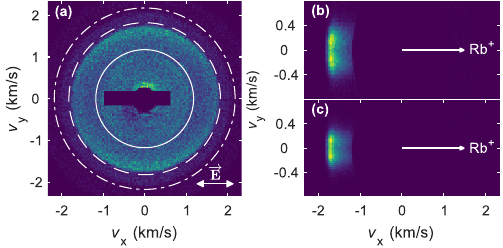}%
\caption{(a) Two-dimensional velocity image of $^{85}$Rb$^+$ ions for droplets with $\langle R \rangle$ = 53 {\AA}. The annotated white circles mark the regions of the \ce{Rb2}(\atSu) state and \ce{Rb2}(\XsSg) Coulomb explosion channels, see text. The double-headed arrow indicates the polarization direction of the laser pulse.  (b)-(c): Recoil-frame covariance map of \ce{Rb+} relative to \ce{Rb+} produced in Coulomb explosion of \ce{Rb2}(\atSu) for (b): $\langle R \rangle$ = 53 {\AA} and (c): $\langle R \rangle$ = 42 {\AA}. }
\label{fig-image-covariance}
\end{figure}

For visualization, we first show the two-dimensional (2D) velocity image of \ce{Rb+}, i.e. the number of ions detected as a function of $v_x$ and $v_y$, \autoref{fig-image-covariance}(a). With reference to previous works~\cite{kristensen_laser-induced_2023}, we identify the signal between the full and the dashed (dashed and dot dashed) annotated circles as \ce{Rb+} ions created by double ionization of \ce{Rb2} in the \atSu{} (\XsSg{}) state and subsequent Coulomb explosion. Next, we determine the recoil-frame covariance map~\cite{slater_covariance_2014,frasinski_covariance_2016,vallance_covariance-map_2021} of the angular distribution in the detector plane for \ce{Rb+} ions correlated with \ce{Rb+} ions to get insight into how they are emitted with respect to each other. Here it is done for the ions in the radial range corresponding to the \atSu{} channel. The results, obtained for $\langle R \rangle$ = 53 {\AA} and 42 {\AA} are displayed in \autoref{fig-image-covariance}(b) and (c), respectively. The white arrow represent the reference direction of one of the \ce{Rb+} ions and the covariances with the counter ions are shown relative to this direction. The covariance map in \autoref{fig-image-covariance}(b) exhibits a two-peak structure with maxima at \SI{186}{\degree} and \SI{174}{\degree}. For the smaller droplets, \autoref{fig-image-covariance}(c), a similar structure is seen but the splitting is less with maxima at \SI{184}{\degree} and \SI{176}{\degree}. These observations show that the relative recoil direction of two correlated \ce{Rb+} ions deviate from \SI{180}{\degree}, the value characteristic of an unperturbed Coulomb explosion event~\cite{shepperson_strongly_2017,vallance_covariance-map_2021,allum_multi-channel_2021,walmsley_distinguishing_2024}, and that this deviation increases when the average droplet size increases, consistent with the expectations for the ion deflection mechanism by the droplet discussed above.

Quantitative determination of the relative emission direction of two \ce{Rb+} ions originating from the same parent dimer is achieved by first selecting the ion hits with a kinetic energy $E_\text{kin}$ between 0.77 and 1.35 eV (1.39 and 1.87 eV) corresponding to Coulomb explosion of \ce{Rb2}(\atSu) (\ce{Rb2}(\XsSg)). Here, $E_\text{kin}$ is obtained from the magnitude of the 3D velocity vector. Then, we apply coincidence filtering~\cite{albrechtsen_laser-induced_2024} to the \ce{Rb2}(\atSu) and \ce{Rb2}(\XsSg) data set (ion hits) separately: Two \ce{Rb+} ions, labelled 1 and 2, are coming from the same parent \ce{Rb2} \atSu (\XsSg) if their relative kinetic energies fulfill the criteria:
\begin{align}
  |E_\text{kin}(1) - E_\text{kin}(2)| &\leq \SI{200}{\meV}.
\end{align}
Finally, for such ion pairs in the two data sets, we determine the angle between their 3D velocity vectors, $\theta_\text{rel}$, \autoref{fig:principle}(c), from the inner product. In the following, we use $\theta_\text{dev} = \SI{180}{\degree} - \theta_\text{rel}$ to denote the deviation from the unperturbed axial recoil trajectory.

\begin{figure}
\includegraphics[width=8.5 cm]{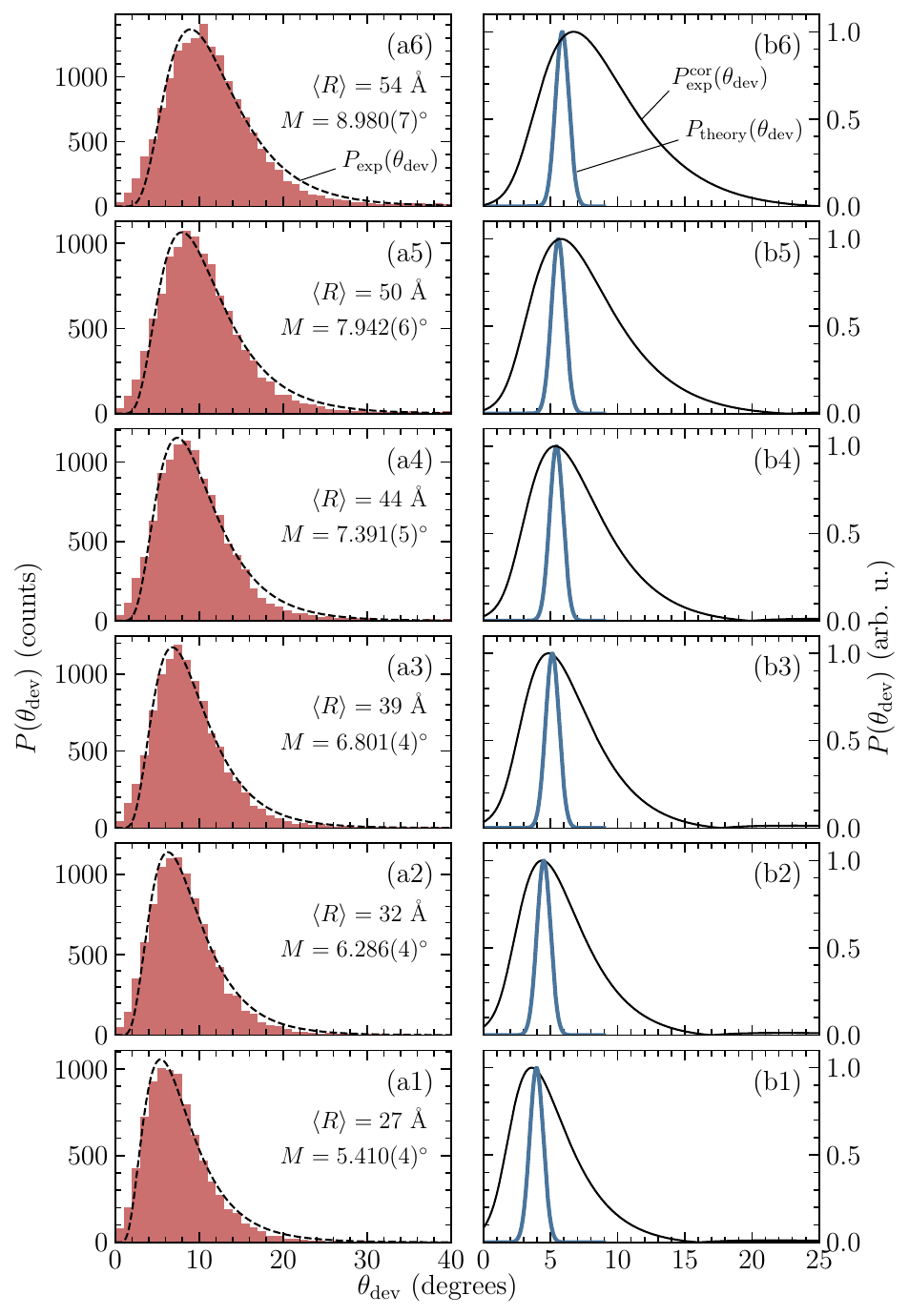}%
\caption{(a1)-(a6): The measured distribution, $P_\text{exp}(\theta_\text{dev})$, of the deviation angles for pairs of \ce{Rb+} ions from Coulomb explosion of \ce{Rb2}(\atSu), represented as histograms with an angular bin size of \SI{1}{\degree}. Results are shown for six different average droplet sizes. The dashed black curves are log-normal fits to the histograms. $M$ is the angle where the fitted log-normal distribution attains its maximum with the uncertainty given in parenthesis.(b1)-(b6):  Black curves: Experimental distributions of $\theta_\text{dev}$ corrected for the spectrometer response, see text. Blue curves: Distributions of $\theta_\text{dev}$ from TDDFT simulations, see text.}
\label{fig-deflection-curves}
\end{figure}

\Autoref{fig-deflection-curves}(a1)-(a6) show the distribution of measured deviation angles, denoted $P_\text{exp}(\theta_\text{dev})$, for \ce{Rb+} ion pairs coming from Coulomb explosion of \ce{Rb2}(\atSu) at six different average droplet radii, $\langle R \rangle$, determined by $T_\text{nozzle}$. It appears that the relative emission angle differs from \SI{180}{\degree} with a magnitude that increases as $\langle R \rangle$ increases, an observation extending and quantifying the information from the covariance maps, \autoref{fig-image-covariance}(b)-(c). The observation of a distribution of deviation angles rather than a single value is ascribed to the fact that the droplets are formed with a log-normal distribution of sizes~\cite{lewerenz_new_1993}. The dashed black curves in the panels show that for each $\langle R \rangle$, a log-normal distribution provides a good fit to $P_\text{exp}(\theta_\text{dev})$.

The accuracy on the measurement of $P_\text{exp}(\theta_\text{dev})$ is limited by the resolution of the VMI spectrometer. To estimate this accuracy, we recorded the 3D velocity vectors of \ce{Kr+} ions from Coulomb explosion of gas-phase \ce{Kr2} and determined the corresponding distribution of deviation angles, $P_\text{Kr}(\theta_\text{dev})$. Two \ce{Kr+} ions from the same parent molecule should move apart with an angle of \SI{180}{\degree}, so there is no angular deviation of the \ce{Kr+} ions. Consequently, $P_\text{Kr}(\theta_\text{dev})$ represents the inherent spectrometer response function, see the appendix for details. To remove the spectrometer response from the $\theta_\text{dev}$-distributions in \autoref{fig-deflection-curves}(a1)-(a6), we deconvolve $P_\text{Kr}(\theta_\text{dev})$ from each of the log-normal fits. The results, $P_\text{exp}^\text{cor}(\theta_\text{dev})$, are represented by the black curves in \autoref{fig-deflection-curves}(b1)-(b6). Below we compare them to the theoretical results.

\begin{figure}
    \includegraphics[width=0.85\linewidth]{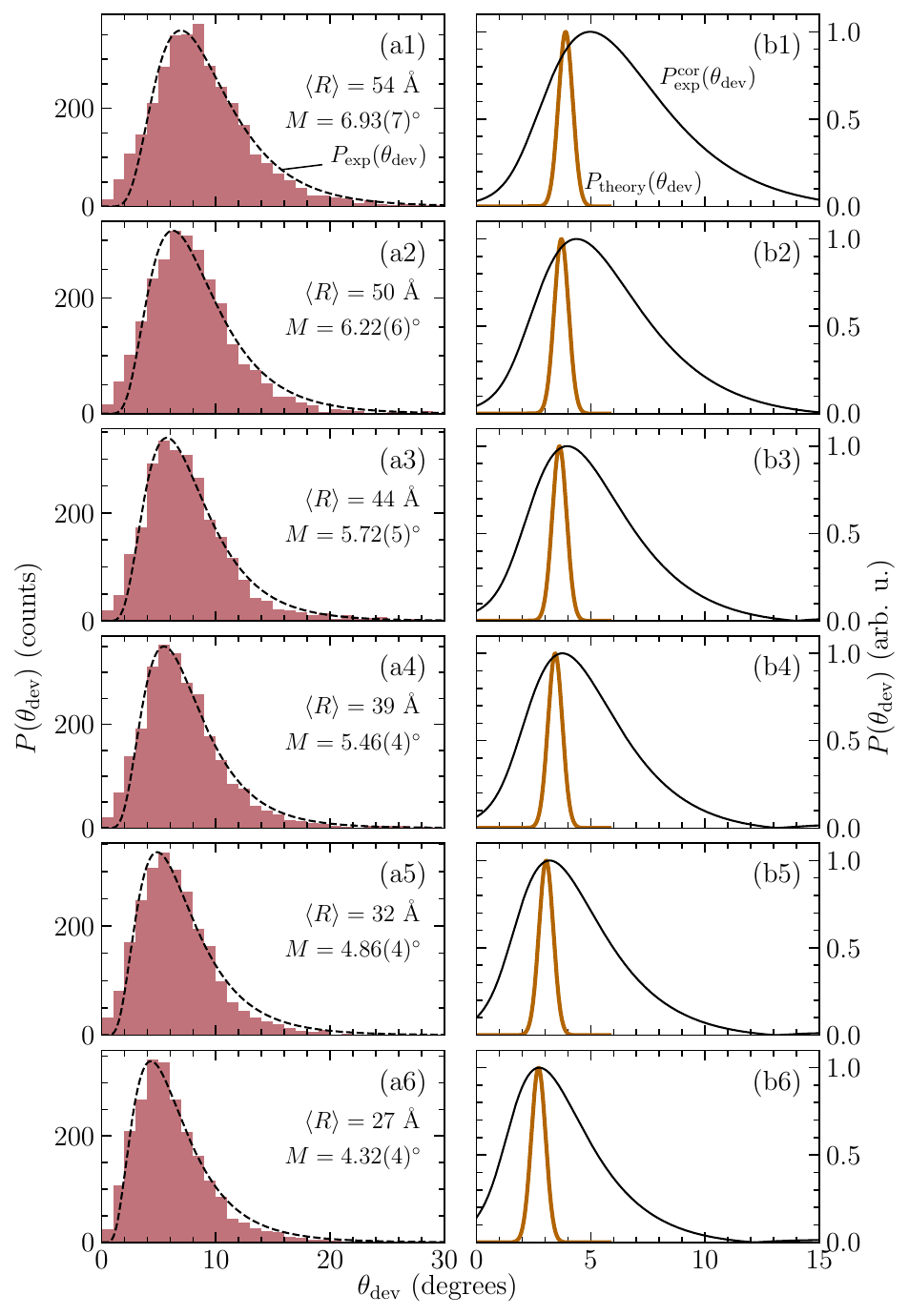}
    \caption{(a1)-(a6): Measured distributions, $P_\text{exp}(\theta_\text{dev})$, of the deviation angles for pairs of \ce{Rb+} ions produced by Coulomb explosion of \ce{Rb2}(\XsSg), represented as histograms with an angular bin size of \SI{1}{\degree}. Results are shown for six different average droplet sizes. The dashed black curves are log-normal fits to the histograms. $M$ is the angle where the fitted log-normal distribution attains its maximum with the uncertainty given in parenthesis. (b1)-(b6): Black curves: experimental distributions of $\theta_\text{dev}$ corrected for the spectrometer response (see text). Orange curves: distributions of $\theta_\text{dev}$ obtained from TDDFT simulations.}
    \label{fig:deflections-singlet}
\end{figure}

Analysis of the angular deviation of the \ce{Rb+} ions from Coulomb explosion of \ce{Rb2}(\XsSg) was also carried out. The results, shown in \autoref{fig:deflections-singlet}, are similar to those displayed in \autoref{fig-deflection-curves} but the angular deviations are smaller, which we ascribe to the \ce{Rb+} ions moving faster apart leaving them less time to interact with the droplet.

As a theoretical reference, we conducted $^4$He-TDDFT simulations~\cite{ancilotto_density_2017,barranco_2017} of the Coulomb explosion of Rb$_2$ initially at its equilibrium position at the surface of $^4$He droplets of different sizes. Only the essential features are accounted for here. Details will be given in a forthcoming article. \ce{Rb2} is set parallel to the droplet surface and the equilibrium configuration is obtained by imaginary time propagation, using sums of atom-atom potentials with the \ce{Rb}-\ce{He} interaction taken from Ref. \cite{patil_adiabatic_1991}. The Coulomb explosion is simulated as instantaneous, by replacing the neutral atoms with their corresponding ions at time $t=0$. The ion-ion repulsion is taken as Coulombic charge-charge interaction, and the helium-ion interaction is taken from Ref. \cite{koutselos_interaction_1990}. The subsequent dynamics are simulated using  $^4$He-TDDFT in which the ion dynamics are described classically and the helium density dynamics  quantum-mechanically on a Cartesian grid with an interval of 0.4~\AA. The dynamics for droplets containing $>$ 10000 atoms ($R \sim$ 48~\AA) were run with a frozen helium density, due to computational cost.

\begin{figure}
\begin{center}
\includegraphics[width=8.5cm]{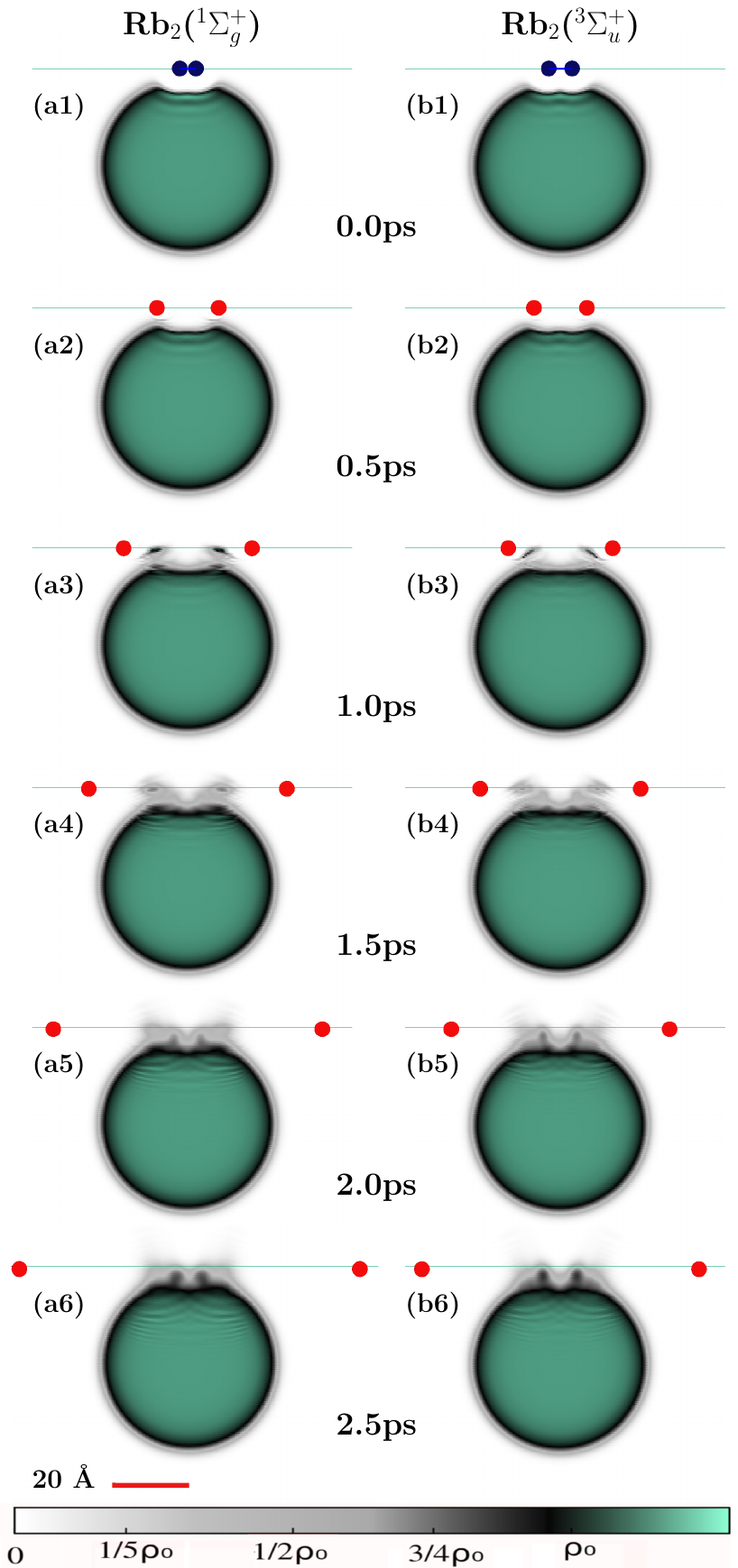}%
\caption{Snapshots every $0.5$~ps following double ionization of (a1)-(a6): \ce{Rb2}(\XsSg), and (b1)-(b6): \ce{Rb2}(\atSu) on a droplet with $R$ = 22 \AA. The droplet is represented by a two-dimensional density cut in the plane containing the two \ce{Rb+} ions, with a  scale  given at the bottom  in units of the bulk superfluid helium density, $\rho_0=0.0218$~\AA$^{-3}$, at zero temperature and pressure.
The red circles represent the \ce{Rb+} ions and the horizontal lines serve as references for the bending of the ion trajectories.}
\label{fig-snapshots}
\end{center}
\end{figure}

\Autoref{fig-snapshots} illustrates the dynamics following double ionization of Rb$_2$ in the \XsSg{} or \atSu{} state on a He droplet containing 1000 atoms, corresponding to $R=22$ \AA. The \ce{Rb+} ions gradually move apart, \autoref{fig-snapshots}(a2)-(a6) and (b2)-(b6), as they would in the gas phase. At the same, time the droplet is attracted by the positive charges causing two chunks of helium density to detach from the droplet and move towards the ions, \autoref{fig-snapshots}(a3) and (b3). The ions are, however, too fast so the density chunks remain above the droplet and eventually evaporate or fall back onto it \autoref{fig-snapshots}(a4)-(a6) and (b4)-(b6). As a result, the ions leave the droplets with no He atoms attached, which agrees with what we observe experimentally.

\begin{figure}
\includegraphics[width=9cm,clip]{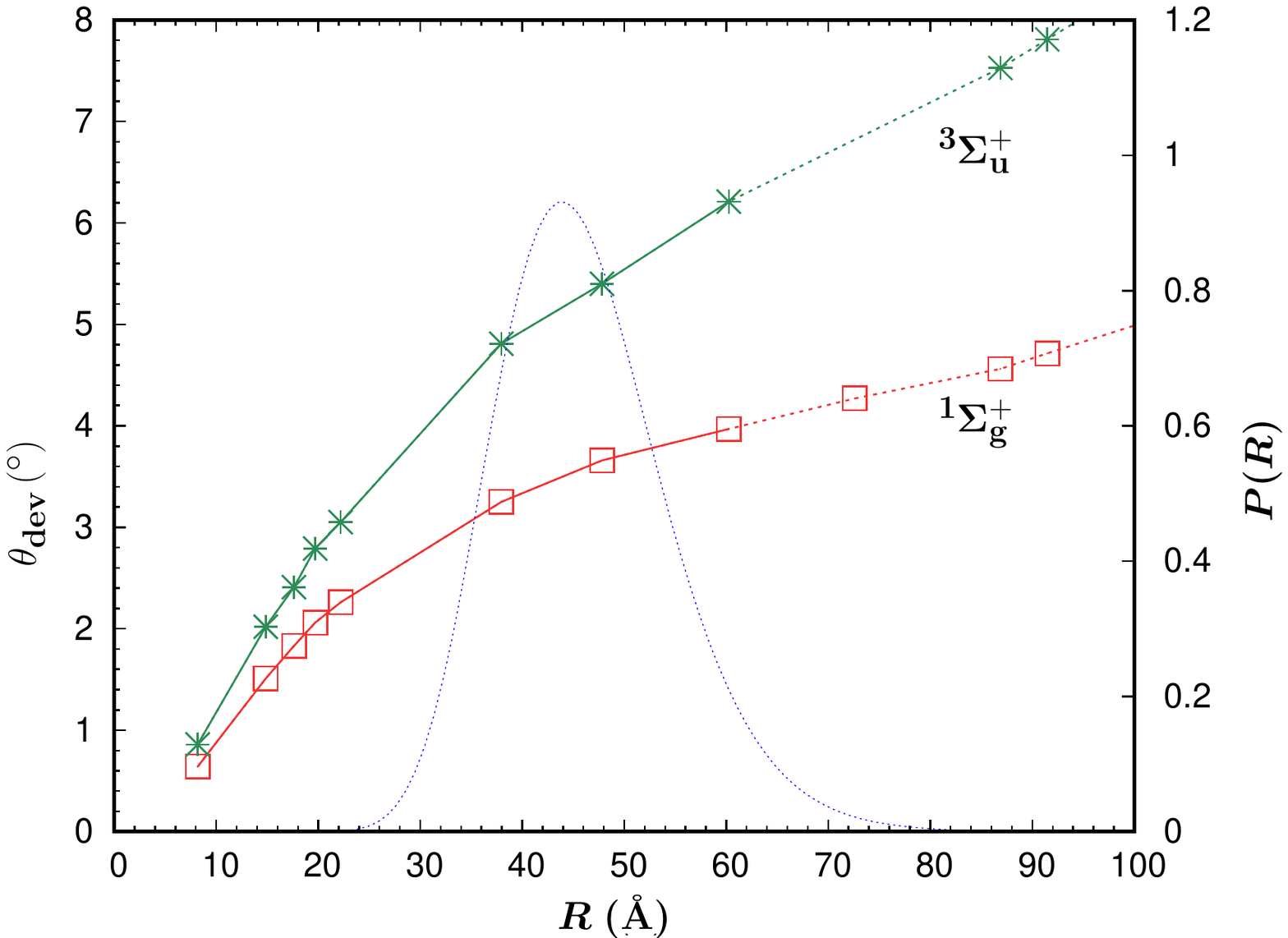}
\caption{Angular deviation of the \ce{Rb+} ions as a function of the droplet radius $R$ obtained from the TDDFT simulations. The blue curve shows the expected distribution of droplet sizes for $T_\text{nozzle} = 13$ K corresponding to $\langle R \rangle=44$ \AA.}
\label{fig-devangle-exp-theo-R}
\end{figure}

While the \ce{Rb+} ions move apart, they are also attracted to the droplet seen by the red circles gradually sinking below the horizontal reference lines. The bending of the ion trajectories is larger for the ions from \ce{Rb2}(\atSu) than those from \ce{Rb2}(\XsSg) consistent with the experimental findings. The simulations were carried out for several droplet radii, $R$, and \autoref{fig-devangle-exp-theo-R} shows $\theta_\text{dev}$ as a function of $R$ for \ce{Rb+} ions from the two quantum states. 

To compare the experimental results with the simulations, we need to account for the fact that in the experiment, the droplets are formed with a size distribution well described by a log-normal distribution~\cite{lewerenz_new_1993}. The width and position of the distribution is determined by $T_\text{nozzle}$. Therefore, for each of the for the six different $T_\text{nozzle}$ used in the experiment, we transform the droplet size distribution to a distribution of deviation angles, $P_\text{theory}(\theta_\text{dev})$ using $\theta_\text{dev}(R)$ from \autoref{fig-devangle-exp-theo-R}. Details are given in the appendix. The results are displayed by the blue curves in \autoref{fig-deflection-curves}(b1)-(b6). The centers of the experimental distributions agree well with those of $P_\text{theory}(\theta_\text{dev})$ but the experimental curves are much broader than the simulated ones.

We have examined several factors that could influence the theoretical modelling. One is that the alkali dimers do not lie perfectly flat on the droplet surface, rather they are characterized by an angular distribution of the dimer axis with respect to the surface normal~\cite{guillon_theoretical_2011,kristensen_nonadiabatic_2025}. We found that the difference in $\theta_\text{dev}$ for a dimer parallel to the surface and one tilted to the edge of the angular distribution is $\sim$~\SI{2}{\degree}, i.e. much less than the difference in the width of $P_\text{exp}^\text{cor}(\theta_\text{dev})$ and $P_\text{theory}(\theta_\text{dev})$. Another factor is the possible presence of non-spherical droplets. If a droplet is elongated, a fragment ion departing along the major axis interacts longer with the droplet and is thus deflected more than if the droplet had been spherical. Likewise, if a fragment ion moves out perpendicular to the major axis, the deflection will be less than for a spherical droplet. Thus, non-spherical droplets can explain both smaller and larger deflection angles. Such droplets may form if they contain one (or several) vortices; for instance, the presence of one linear vortex flattens the droplet. Simulations have shown that vortices, once created, are stable in droplets of the size considered in our experiment~\cite{ancilotto_vortex_2015,coppens_capture_2017,garcia-alfonso_quantized_2023} but an experimental proof for their existence remains elusive. As such, we cannot currently conclude that non-spherical droplets are the main cause of the broad experimental $\theta_\text{dev}$ distributions.

\section{Conclusion and outlook}

In a combined experimental and theoretical study, we showed that the relative emission angle of \ce{Rb+} fragment ions from Coulomb explosion of \ce{Rb2} located on the surface of a helium nanodroplet is less than \SI{180}{\degree} due to the attraction of each \ce{Rb+} ion to the droplet. This angular deviation, the size of which depends on the droplet size and the initial molecular structure, will affect the Coulomb explosion of any molecule on He droplet surfaces including other alkali dimers and oligomers. Here we found that the maximum of the measured angular deviation distributions agree with TDDFT calculations assuming standard droplet size distributions~\cite{toennies_superfluid_2004}.

We believe that our technique opens the way to measuring sizes of individual droplets, thereby fulfilling the long-sought goal of unraveling their influence on many droplet properties and dynamical processes occurring inside them. In addition, our results point to new opportunities including 1) Post-selecting a distribution of droplet sizes simply by sorting out the ion pais with a relative emission angle in a restricted range. Such selection should reduce inhomogeneous broadening in laser-induced alignment experiments~\cite{kranabetter_nonadiabatic_2023,kristensen_nonadiabatic_2025}. 2) Coulomb explosion of triangular-shaped homonuclear alkali trimers~\cite{kranabetter_structure_2024}, which will create three identical fragment ion species. Detection of different angles between the three possible ion pairs would indicate and may be used to quantify non-spherical droplets and thus shed light on their possible angular momentum~\cite{verma_shapes_2020}.  3) Coulomb explosion of molecules residing on the surfaces of other nano-objects, for instance droplets of neon~\cite{muller_cooperative_2015,morlock_2026} or argon~\cite{awali_time_2013,bohlen_excitation_2022}. Measuring the bending of the trajectories of the fragment ions could allow characterizing the shape and size of the droplets.

\section*{Acknowledgement}
H.S. acknowledges support from The Villum Foundation through a Villum Investigator Grant No. 25886. We also acknowledge Jan
Thøgersen for invaluable help with optical setups and maintaining the laser system.

\section*{Data availability}
The data that support the findings of
this Letter are available from the authors upon reasonable request.

\section{Appendix}
\label{sec:Appendix}

\subsection{Spectrometer response function}\label{supp:detector_response}
\begin{figure}[!ht]
    \centering
    \includegraphics[width=\linewidth]{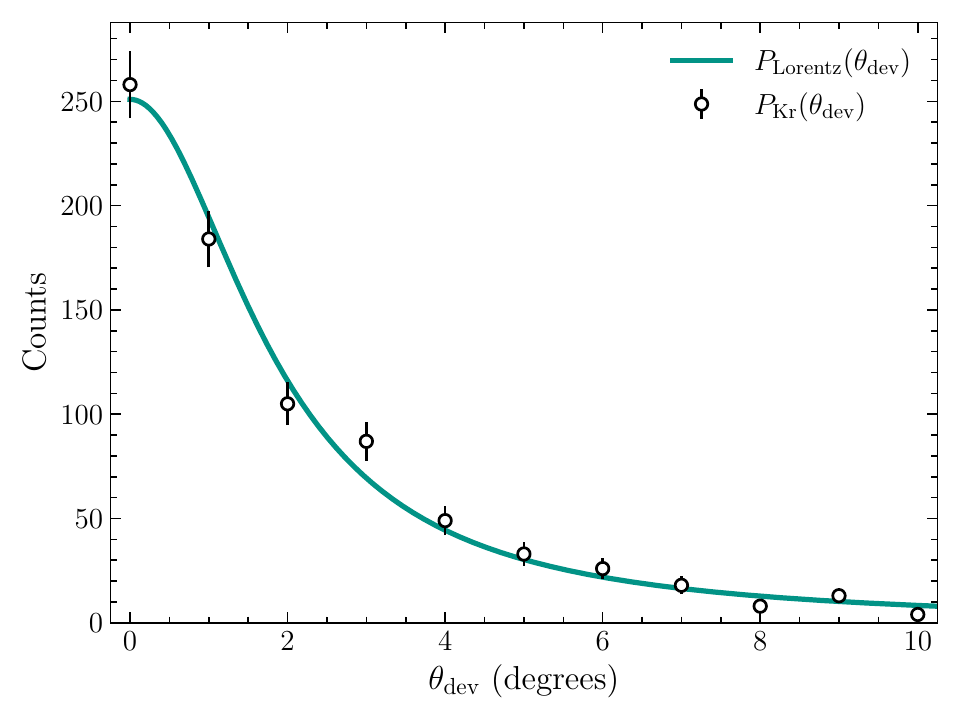}
    \caption{Measured deviation angle distribution for the Coulomb explosion of \ce{Kr2} molecules, together with a Lorentzian fit to the data.}\label{fig:Kr_deflections}
\end{figure}

To characterize the instrumental response of the velocity map imaging (VMI) spectrometer and the data acquisition system, we measure the deviation angle distribution, $P_\text{exp}(\theta_\text{dev})$, for a system whose distribution must be extremely narrow about $\theta_\text{dev}=0$ (prefereably approaching a Dirac delta function), namely the Coulomb explosion of a gas-phase dimer. In this case, momentum conservation requires the two fragments to recoil at an angle of \SI{180}{\degree} relative to one another. In practice, however, the finite time resolution of the TPX3CAM~\cite{fisher-levine_timepixcam_2016} and the resolution of the VMI broaden this ideal distribution through a convolution with the instrumental response function. Furthermore, since the time-of-flight (ToF) depends non-linearly on the mass-to-charge ratio of the ionic fragment, $\text{ToF} \propto \sqrt{m/q}$, the response function is itself mass- and charge-dependent~\cite{bromberger_shot-by-shot_2022}. We therefore characterize the response function using \ce{Kr2}, as the atomic mass of Kr (\SI{83.80}{u}) closely matches that of Rb (\SI{85.47}{u}). The measured response function is shown in \autoref{fig:Kr_deflections}.

The measured distribution is well described by a Lorentzian profile. With the response function $P_\text{Kr}(\theta_\text{dev})$ thus established, the detector response can be removed from the measured distribution by assuming the convolution relation,
\begin{equation}
    P_\text{exp}(\theta_\text{dev}) = P_\text{exp}^\text{cor}(\theta_\text{dev}) * P_\text{Kr}(\theta_\text{dev}),
\end{equation}
and solving for the corrected distribution $P_\text{exp}^\text{cor}(\theta_\text{dev})$. In practice, this deconvolution is performed using a Fourier-domain approach, specifically the Wiener deconvolution. Importantly, both the measured distribution $P_\text{exp}(\theta_\text{dev})$ and the response function $P_\text{Kr}(\theta_\text{dev})$ are replaced by their respective fits prior to computing $P_\text{exp}^\text{cor}(\theta_\text{dev})$. 

\subsection{Construction of theoretical deviation distributions}
From the $^4$He-TDDFT simulations that are shown in \autoref{fig-devangle-exp-theo-R}, we can directly relate a given droplet size to an angular deviation.
To interpolate between the calculated points, we found that a logarithmic function of the form $\theta_\text{dev}(N)=a\log(b N) + c$, where $a$, $b$ and $c$ are fit parameters, fits the data well for the droplet size range of the experiments. Note that we have converted $R$ to the number of He atoms, $N$, using the conventional expression $R = 2.22 N^{\frac{1}{3}}$\,\AA~\cite{brink_density_1990}.

In the experiments, we assume the standard log-normal distribution of droplet sizes according to~\cite{toennies_superfluid_2004, harms_density_1998}
\begin{equation}
    P(N) = \frac{1}{\sqrt{2\pi} N\delta_N}\exp\left[-\frac{(\ln{N} - \mu_N)^2}{2\delta_N^2}\right],
\end{equation}
where the parameters $\delta_N$ and $\mu_N$ in the sub-critical regime are uniquely determined by the average number of He atoms $\langle N \rangle$, namely $\delta_N \simeq 0.55$ and $\mu_N = \ln{\langle N \rangle} - \delta_N^2/2$ ~\cite{harms_density_1998}. Experimentally, $\langle N \rangle$ is determined by $T_\text{nozzle}$~\cite{toennies_superfluid_2004}.
Since the logarithmic fit to the simulations is a bijection, it allows us to transform the droplet size distribution $P(N)$ into a distribution of angular deviations $P(\theta_\text{dev})$ via the (Jacobian) coordinate transformation
\begin{equation}
    P(\theta_\text{dev}) = \left|\frac{\text{d}N}{\text{d}\theta_\text{dev}}\right|P(N).
\end{equation}
Now, given the average droplet size, $\langle R \rangle$, we can obtain the corresponding theoretical distribution $P_\text{theory}(\theta_\text{dev})$ via a Jacobian coordinate transformation.
This is what is shown as blue curves in \autoref{fig-deflection-curves}(b1)-(b6) and as orange curves in \autoref{fig:deflections-singlet}(b1)-(b6).

\end{document}